\documentclass[a4paper,11pt]{article}
\usepackage{pos}
\usepackage{upgreek}
\title{First Results of the Auger Radio Infill SKALA Extension (ARISE)}

\manuallySeparateAuthors

\author*[a]{Carmen Merx}
\author[b, 1]{ for the Pierre Auger Collaboration}

\affiliation[a]{Institute for Astroparticle Physics (IAP), Karlsruhe Institute of Technology (KIT),\\76021 Karlsruhe, Germany}
\affiliation[b]{Observatorio Pierre Auger, Av. San Martín Norte 304, 5613 Malargüe, Argentina}

\emailAdd{carmen.merx@kit.edu}
\emailAdd{spokespersons@auger.org}

\note{Full author list at \url{https://www.auger.org/archive/authors_2026_07.html}.}

\abstract{The Auger Radio Infill SKALA Extension (ARISE) is a new radio detector array installed in 2025 at the Pierre Auger Observatory in Argentina. ARISE comprises 18 SKALA~v2 antennas, each featuring two polarization channels, deployed within 100 m of a surface detector station in the 433 m array of the Observatory, where surface stations are complemented by underground muon detectors. This surface detector station provides the trigger for simultaneous readout of all ARISE antenna channels. The wide frequency range of ARISE, spanning 50–350 MHz, encompasses the sub-band of optimum signal-to-noise ratio for air-shower radio emission against the Galactic radio background and, in combination with the dense antenna spacing, enables a relatively low detection threshold. ARISE therefore aims to achieve full detection efficiency for near-vertical air showers above a few 100 PeV to deliver low systematic uncertainties in physics analyses combining radio measurements with coincident muon detector data. 
We present a first analysis of several 100 air showers measured with ARISE during its first nine months of operation, providing an initial validation of the detector setup.
}

\FullConference{29th European Cosmic Ray Symposium (ECRS2026)\\
29 June - 3 July 2026\\
Santiago de Compostela, Spain\\}

\begin{document}
\maketitle

\section{Introduction}

ARISE, the Auger Radio Infill SKALA Extension, is a new pathfinder radio array at the Pierre Auger Observatory~\cite{PierreAuger:2015eyc}. It comprises six stations of three SKALA~v2 antennas~\cite{7297231} detecting the radio signal in the band of $50-350\,$MHz, arranged in two concentric circles of approximately 100~m and 200~m diameter around one station of Auger surface detector (SD). This SD station triggers the local ARISE data acquisition system featuring a version of the TAXI board~\cite{TAXI} developed for an enhancement of IceCube's surface array~\cite{Shefali:2025icrc,Venugopal:2026K2}. Due to its detector geometry and location in the denser area of the Pierre Auger Observatory, it is suitable for detecting air showers in the transition region between Galactic and extragalactic cosmic rays around $100\,$PeV and above~\cite{Verpoest:2025Oh}. 

With ARISE we strive to accomplish two major goals: First, we want to demonstrate full efficiency of the array for vertical and mildly inclined air showers with zenith angles less than $40^\circ$. Simulation studies have shown that we can expect to reach full efficiency around a few $100\,$PeV~\cite{Verpoest:2025Oh}. Second, we aim to combine ARISE radio measurements with the Auger underground muon detectors in the same area for simultaneous measurement of $X_\mathrm{max}$ and the size of the muonic shower component. This will provide event-by-event information on the mass of the primary particle~\cite{Holt:2019fnj,Flaggs:2023exc}.

ARISE was deployed in 2025 and started commissioning data-taking in December 2025. After improving detector operations with a remote-control monitoring system, regular data-taking was commenced in April 2026. 
Further details on the set up of ARISE can be found in \cite{SchroederARENA2026}, and first air-shower measurements were shown in \cite{Merx:2026q9}. Here we present an updated analysis including improvements in the data processing and additional events measured through August 2026.

\begin{figure}[!htbp]
\centering

\includegraphics[height=6cm]{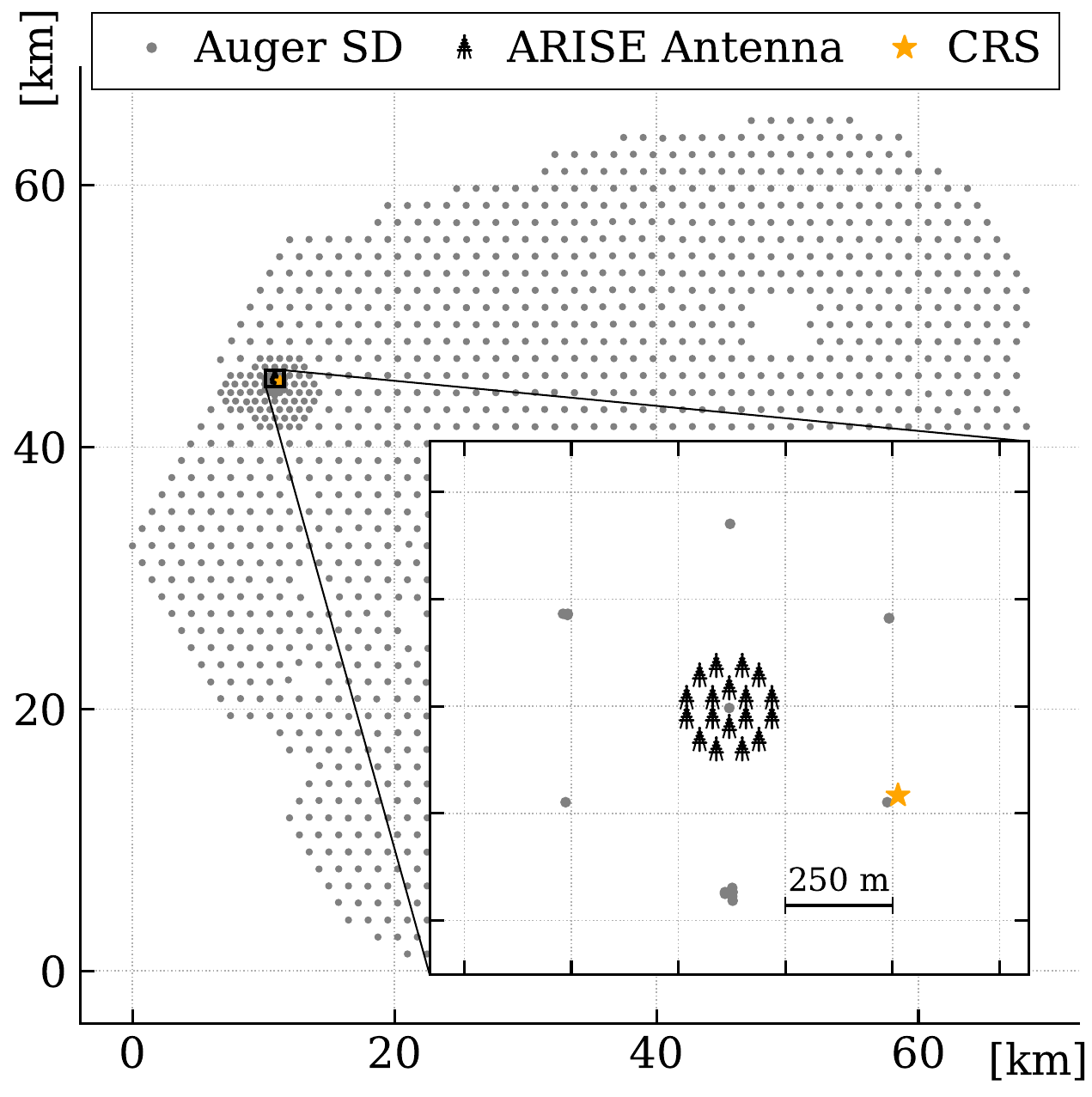}
\label{fig:ARISE_Inset}
\hspace{0.1\textwidth}
\centering
\includegraphics[height=6cm]{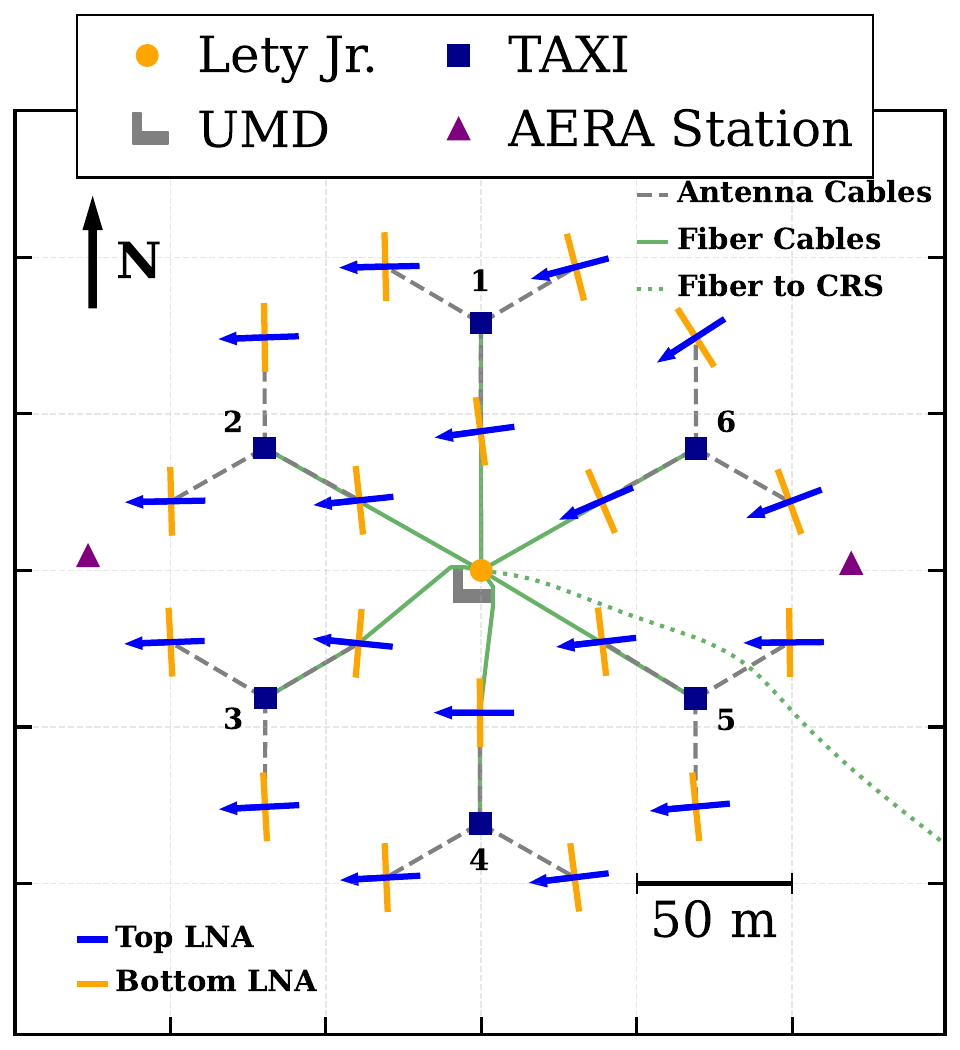}
\caption{Left: Position of ARISE (antennas not to scale) within the denser region of the Pierre Auger Observatory, where radio antennas of AERA~\cite{PierreAuger:2025nal} and underground muon detectors (UMDs)~\cite{PierreAuger:2025yvq} are located as well. Inset: Layout of the individual antennas in two concentric circles around the surface detector ``Lety Jr''. Right: More detailed depiction of all 18 antennas and their orientations.}
\label{fig:ARISE_Map}
\end{figure}

\section{Air-Shower Detection with ARISE}

When an air shower sweeps the array, the surface detector in the center of ARISE sends a signal simultaneously to all six stations as soon as the trigger threshold is reached. Upon receiving this trigger signal, the TAXIs in all ARISE stations read out the radio traces. After each day of recording, we compare the timestamps of the measured event candidates to a set of SD events which have passed the trigger criteria of the T3-level \cite{PierreAuger:2005xbq}. We only keep ARISE events within $5\,$\textmu s of the T3-level SD events to search for air showers. The candidate events are then preprocessed using a substantially improved procedure compared to \cite{Merx:2026q9}. DAQ artifacts are removed, and constant time offsets between ARISE and SD and between antennas are corrected. These offsets were determined using a data-driven approach.

The reconstruction of air-shower events for ARISE is then performed using a hybrid approach together with the SD array with $433\,$m spacing (SD-433) \cite{BrichettoOrquera:202340} of the Pierre Auger Observatory. The measured data of ARISE and other detectors at the Pierre Auger Observatory are being merged based on their timestamp, and the reconstruction of air showers is subsequently carried out using the Offline analysis framework~\cite{PierreAuger:2011btp} provided by the Pierre Auger Collaboration.

\begin{figure}[bp]
\begin{center}
\includegraphics[width=0.9\linewidth]{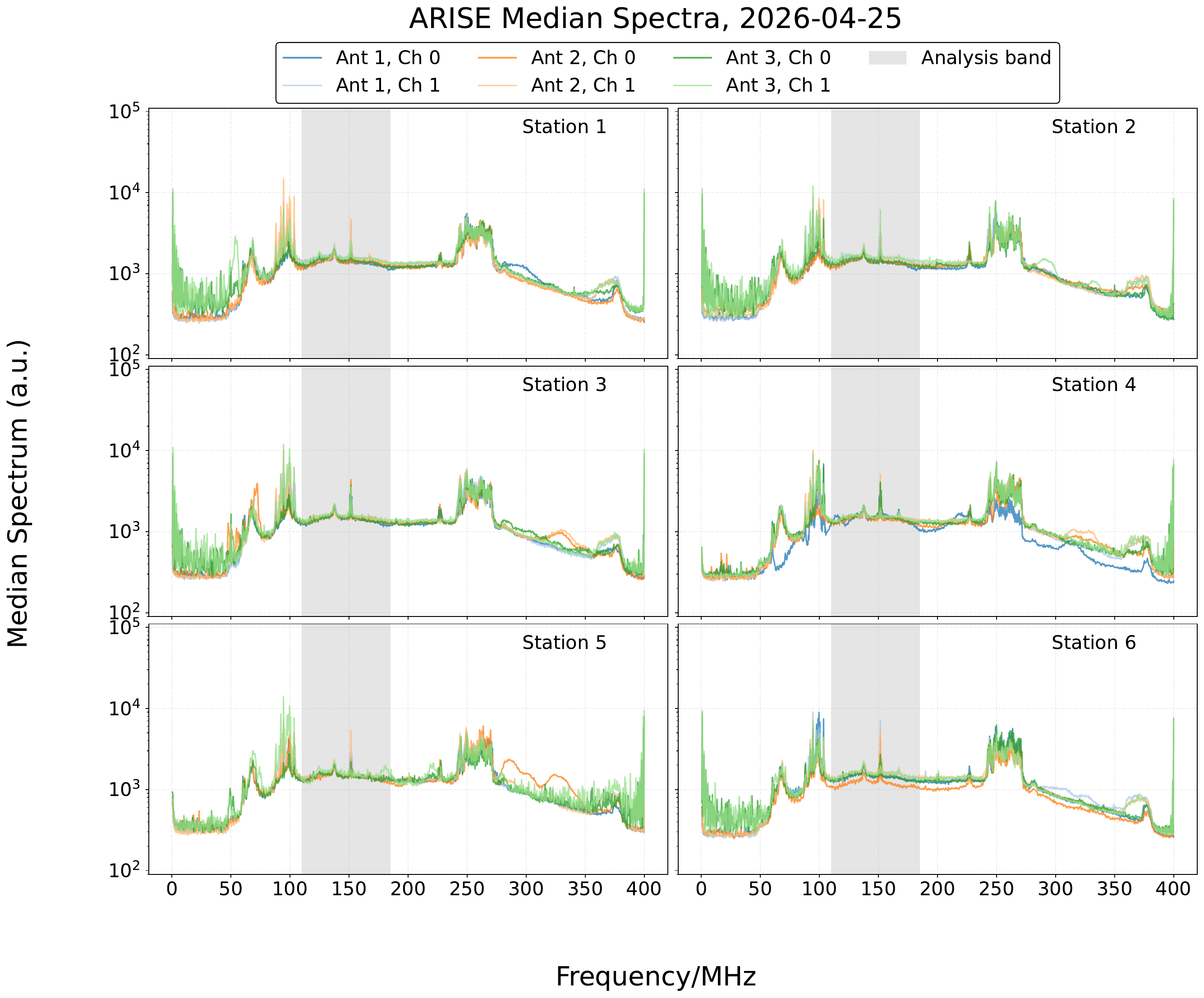}
\caption{ARISE median spectra per station calculated from periodically triggered data, using improved data cleaning methods compared to \cite{Merx:2026q9}.}
\label{spectra}
\end{center}
\end{figure}

Within Offline, we limit the analysis band to 110-185~MHz, which is a frequency range chosen for its favorable signal-to-noise ratio with respect to both human-made and Galactic noise \cite{Verpoest:2024fi} (Fig.~\ref{spectra}). In addition, residual narrow-band interferences are being suppressed.

From the recorded voltage traces, the electric field at each antenna is determined by unfolding the antenna response in the frequency domain, using the SD-433 reconstructed arrival direction as input. For each antenna, we then compute the Hilbert envelopes of the east-west and north-south components and take the time at which their quadratic sum, i.e., the instantaneous amplitude of the electric field projected onto the ground plane, is maximal. These signal times, together with the antenna positions, enter an iterative plane-wave fit  resulting in an estimate of the air-shower arrival direction. The fit starts with the four antennas closest to the shower axis. Antennas farther from the shower axis are then added to the fit one at a time and are kept only when they contribute to the fit quality.

Finally, we compare the arrival direction of the ARISE reconstruction with the arrival direction of the SD-433 reconstruction per event and consider the event successfully reconstructed by ARISE if the opening angle between the two is less than $5^\circ$.

\section{First measured events and distributions}
\begin{figure}[bp]
\begin{center}
\includegraphics[height=8cm]{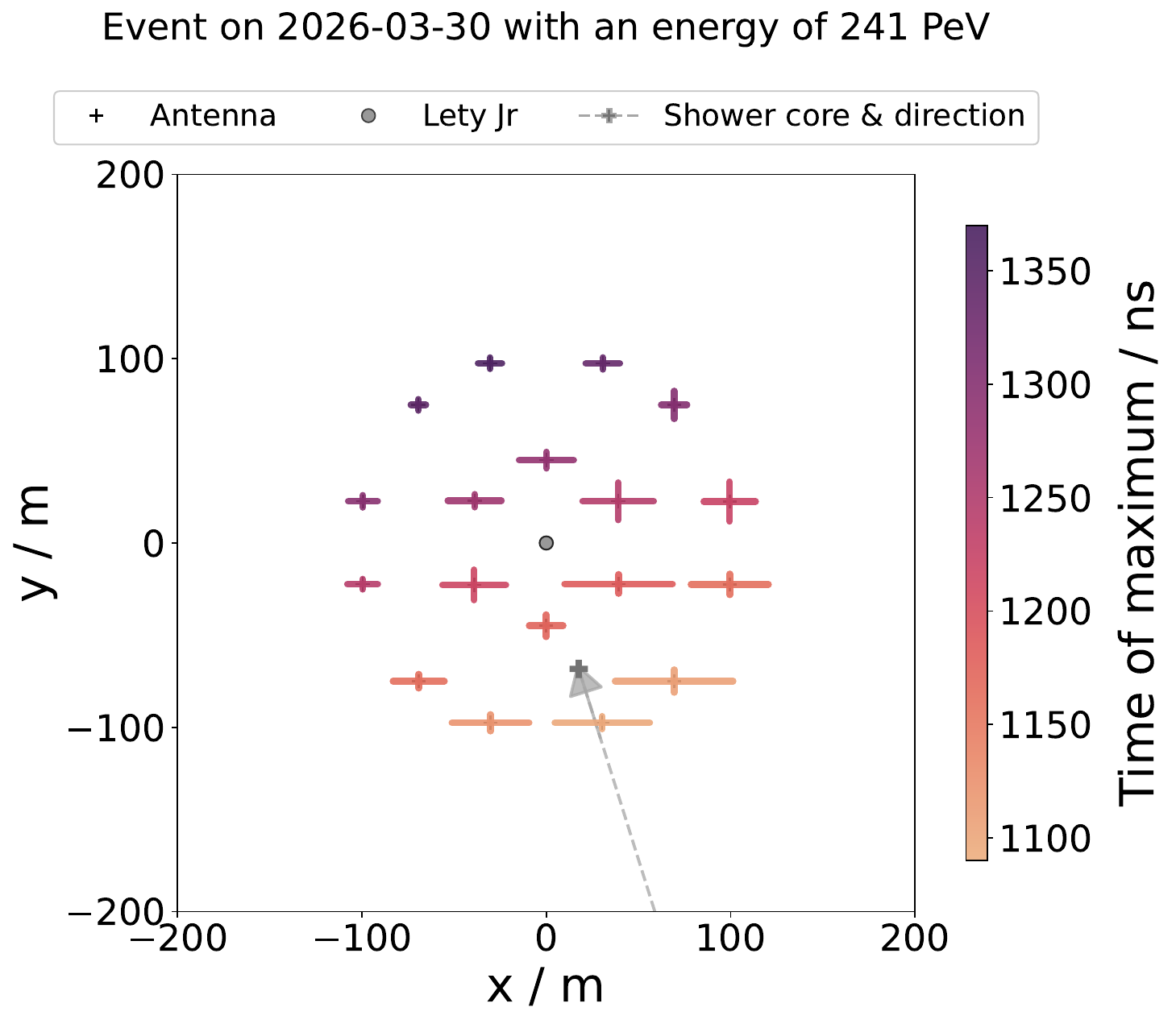}
\caption{This figure shows the footprint of the example event (see text for details).}
\label{Footprint}
\end{center}
\end{figure}
ARISE data recorded between 1 December 2025 and 31 August 2026 were analyzed using the approach described above. Events were selected based on the SD-433 reconstruction of the event: We required an energy above the full efficiency threshold of the SD-433 array at approximately $63\,$PeV, a shower core within $400\,$m of ground distance to the center of ARISE, and a zenith angle below $56^\circ$. Of these, 642 events fulfilled the quality cut of at most $5^\circ$~deviation between the SD-433 and radio reconstructed directions. 

\begin{figure}[!htbp]
\begin{center}
\includegraphics[width=\linewidth]{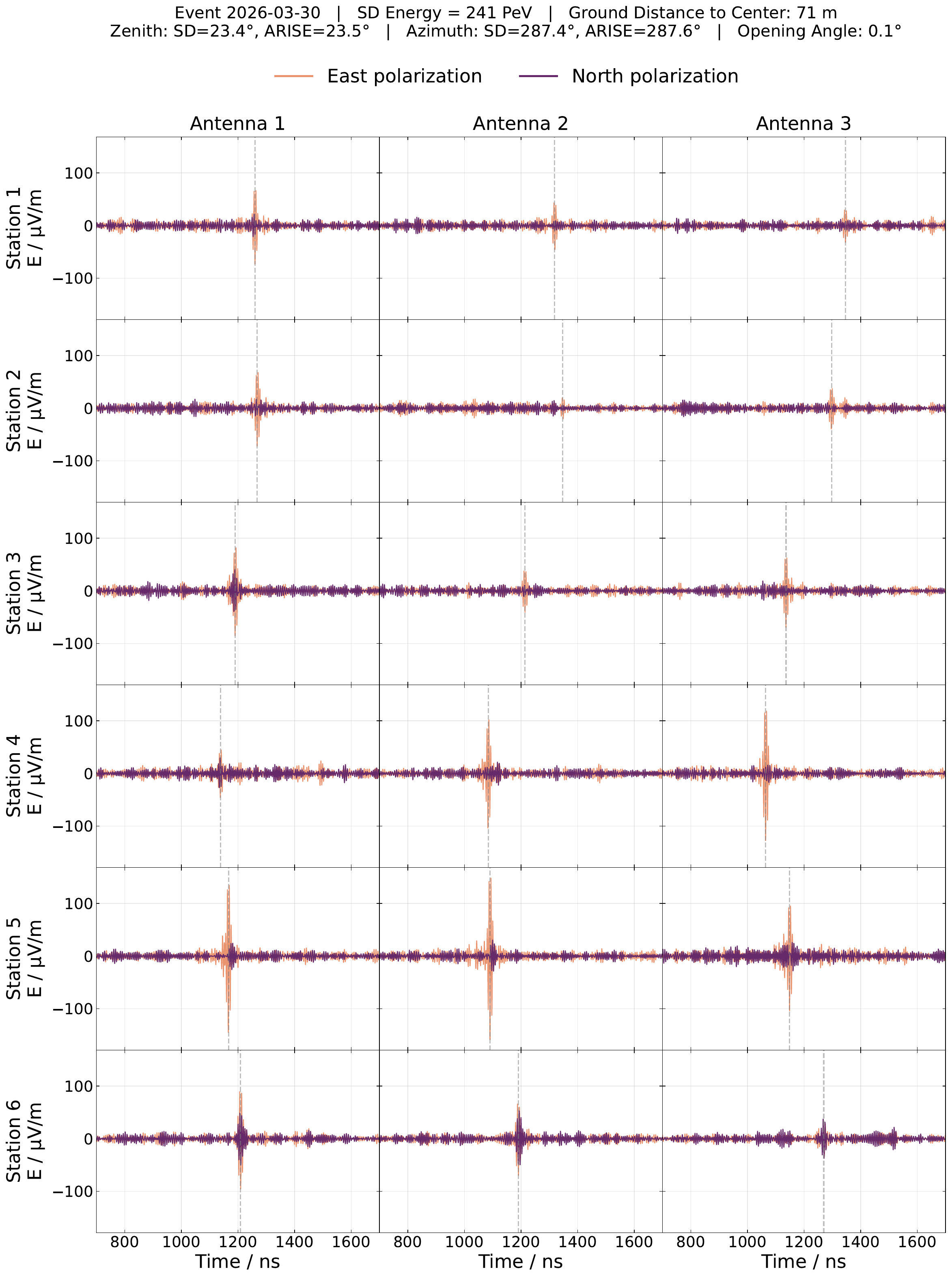}
\caption{Electric-field traces of the example event in north-south and east-west polarizations after deconvolution of the antenna response, showing a clear signal in most of the 18 antennas. The dashed lines mark the signal time. }
\label{Waveforms1}
\end{center}
\end{figure}

An example event  can be seen in Fig.~\ref{Footprint} and Fig.~\ref{Waveforms1}.
The gray line marks the projected shower axis, with the arrow indicating the propagation direction, and the gray cross marks the reconstructed core position. The surface detector is shown at the center with the antennas arranged around it. Each antenna is drawn as a cross whose two arms correspond to the north–south and east–west components of the reconstructed electric field, with the arm length encoding the signal strength and the color encoding the arrival time of the signal peak. 

Fig.~\ref{Waveforms1} shows the radio traces of the event. This event was selected for its excellent direction reconstruction and clear signals in most of the 18 antennas. It was reconstructed by SD-433 with an energy of $241\,$PeV, a zenith angle of $\theta = 23.4^\circ$, and a core located within the array at $71\,$m of its center. The opening angle between ARISE and SD-433 reconstruction is $0.1^\circ$.

\begin{figure}[!htbp]
\centering
\begin{minipage}[t]{0.48\textwidth}
\centering
\includegraphics[width=\linewidth]{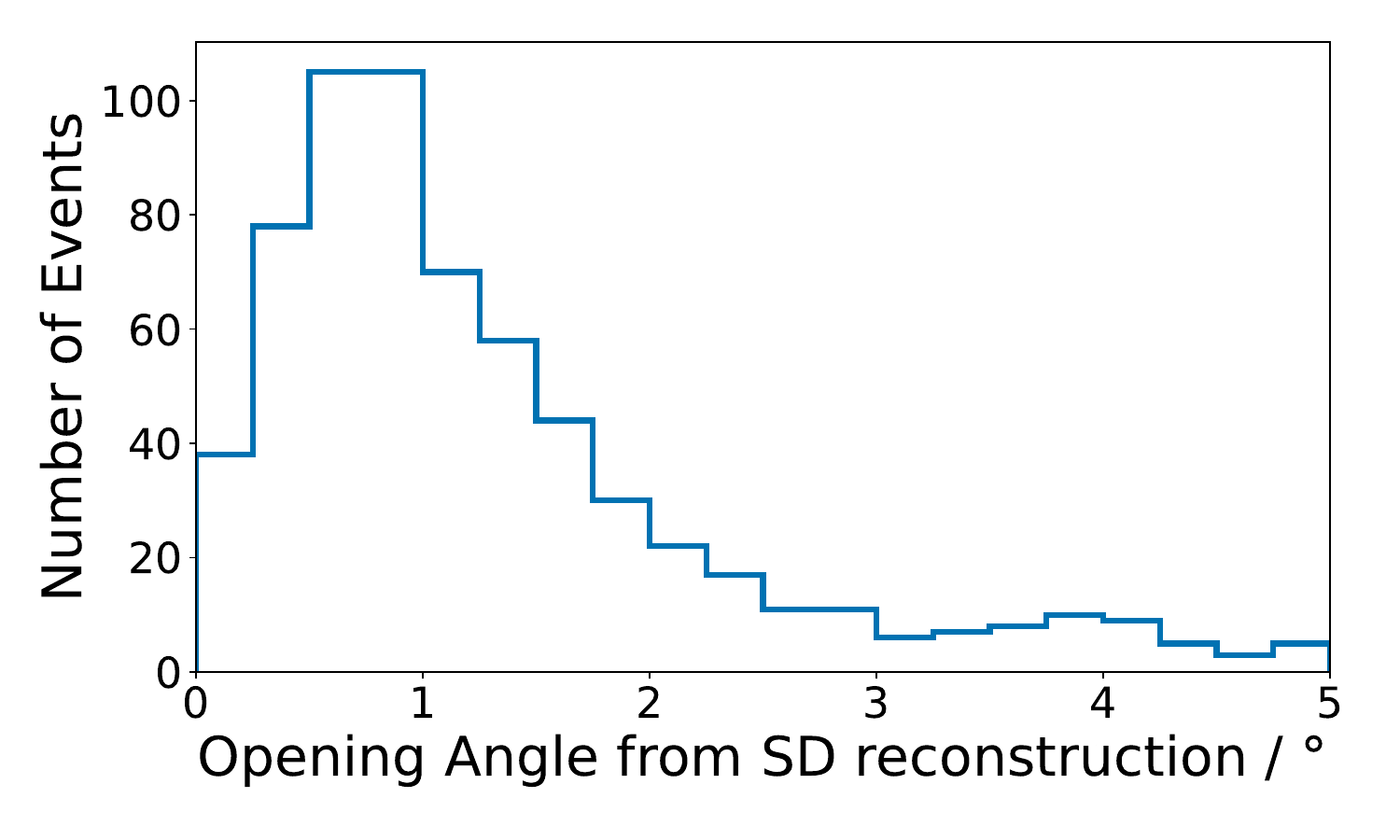}
\caption{Opening angle between arrival directions reconstructed by ARISE and SD-433.}
\label{fig:openingangle}
\end{minipage}
\hfill
\begin{minipage}[t]{0.48\textwidth}
\centering
\includegraphics[width=\linewidth]{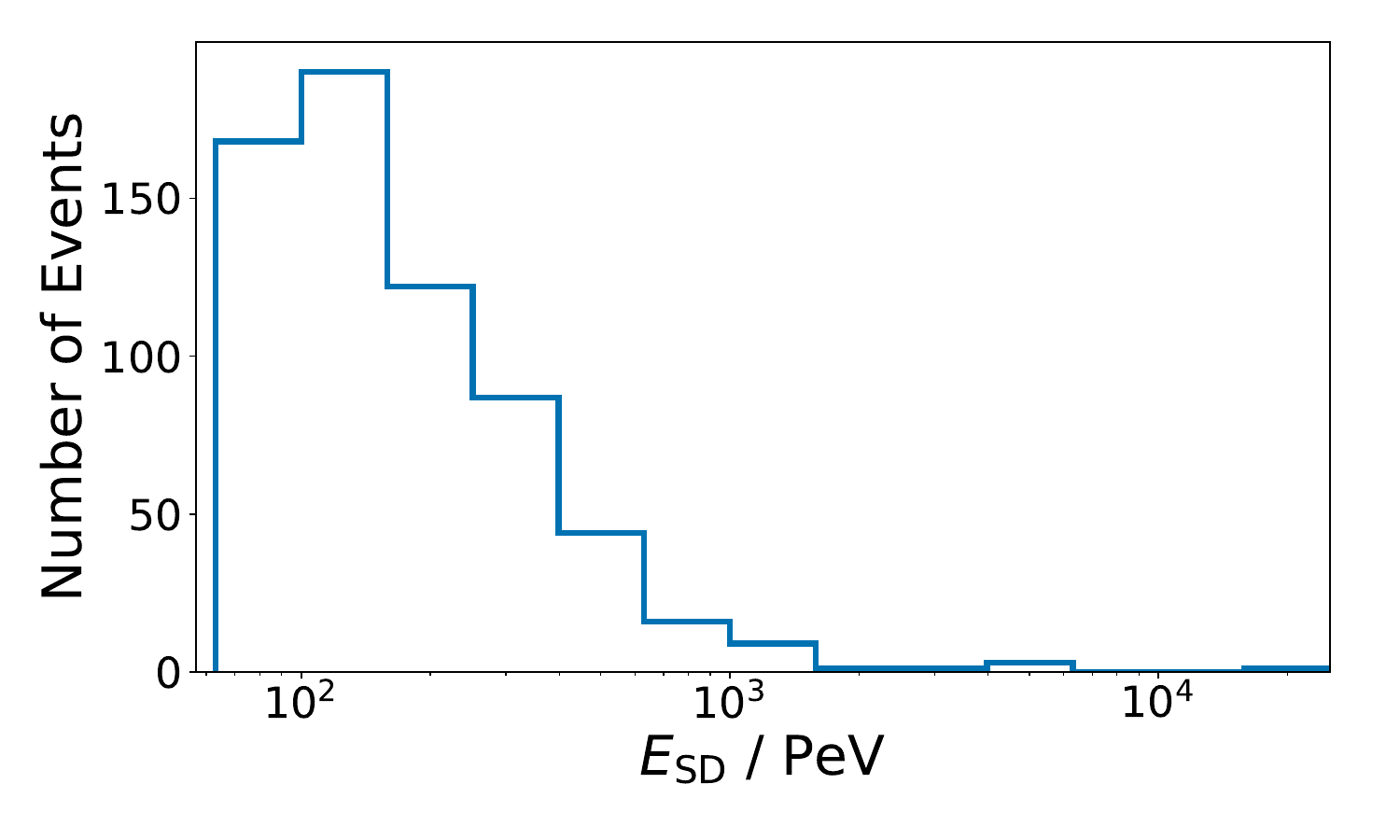}
\caption{Energy as reconstructed by SD-433 of the identified ARISE events.}
\label{fig:energy}
\end{minipage}
\end{figure}

In Fig.~\ref{fig:openingangle} the distribution of opening angles between the ARISE and SD-433 reconstruction of the arrival direction is shown. The peak of the distribution is between $0.5^\circ$ and $1^\circ$, confirming that ARISE is measuring the same air showers as SD-433. Fig.~\ref{fig:energy} shows the distribution of the energy as reconstructed by SD-433 for each air shower above the selection threshold of $10^{16.8}$\,eV ($\approx 63\,$PeV), which is the threshold of full efficiency for SD-433 \cite{PierreAuger:2023dju}. 

\begin{figure}[!htbp]
    \centering
    \begin{minipage}{0.48\textwidth}
        \centering
        \includegraphics[width=\linewidth]{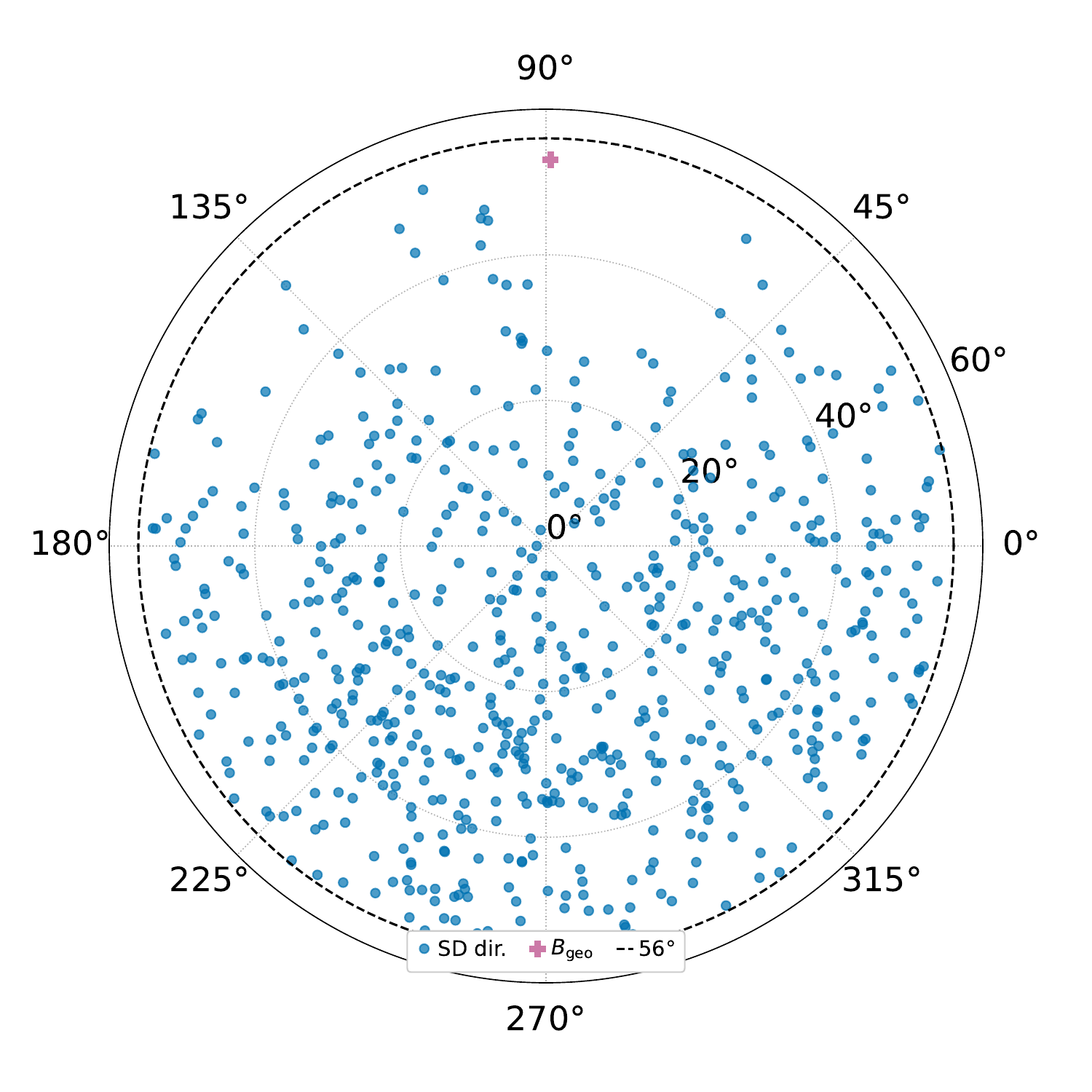}
        \caption{Arrival directions of matched air shower events as reconstructed by SD-433.}
        \label{fig:arrivaldirections}
    \end{minipage}
    \hfill
    \begin{minipage}{0.48\textwidth}
        \centering
        \includegraphics[width=\linewidth]{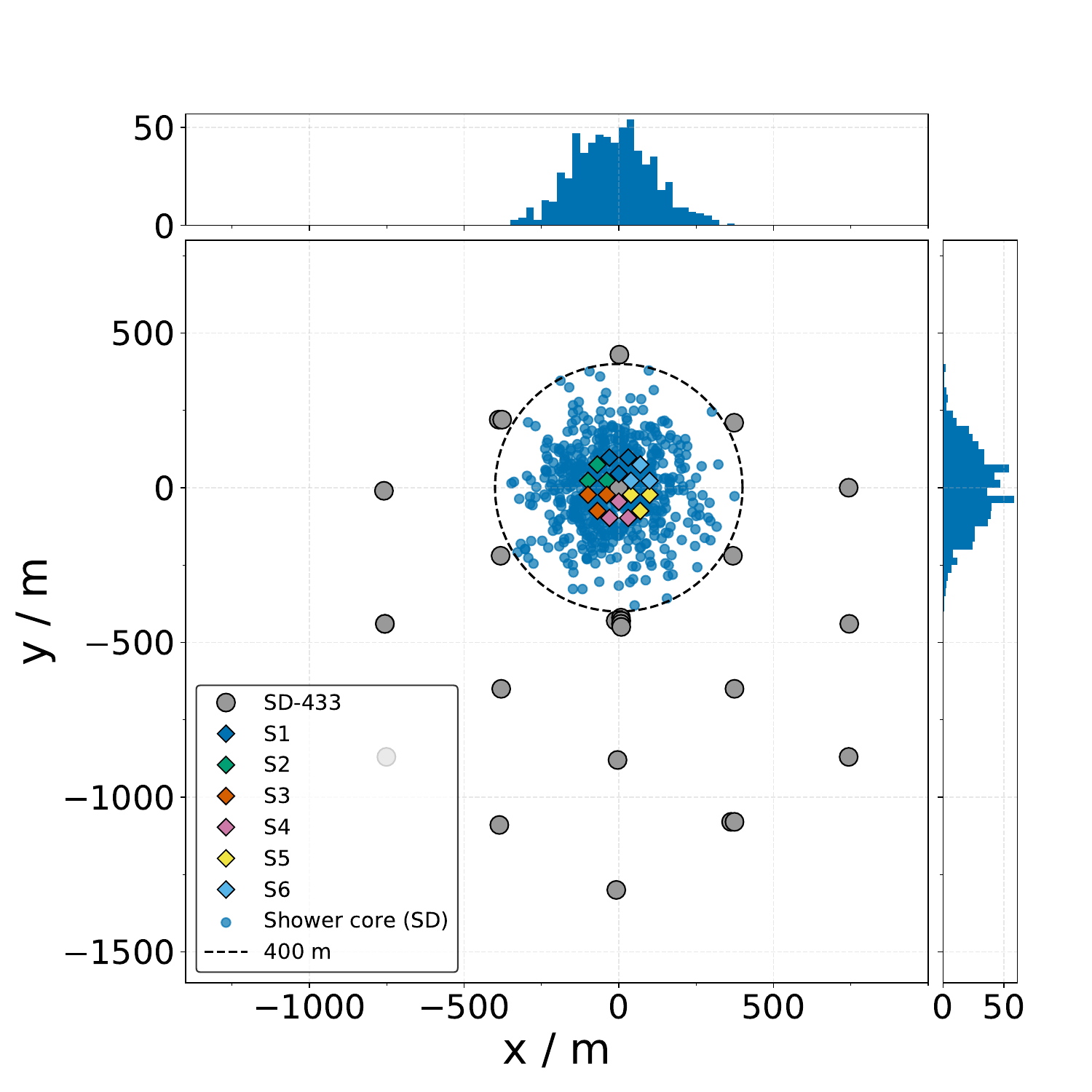}
        \caption{Shower cores as reconstructed by SD-433 with respect to antenna positions of the six ARISE stations (S1-S6) and stations of the SD-433.}
        \label{fig:cores}
    \end{minipage}
\end{figure}

The distribution of arrival directions as reconstructed by SD-433 is shown in Fig.~\ref{fig:arrivaldirections}. The plot shows fewer events coming from the direction of the geomagnetic field, which is expected because the radio emission is dominated by the geomagnetic mechanism. Finally, shower cores distributed around and across the array within $400\,$m of ground distance to the center of ARISE are shown in Fig.~\ref{fig:cores}.

\section{Conclusion \& Outlook}

The Auger Radio Infill SKALA Extension (ARISE) is a new antenna array located in the densest area of the Pierre Auger Observatory. It is composed of six stations with three SKALA~v2 antennas each and it was deployed in 2025. The analysis of data recorded between December 2025 and the end of August 2026 identified 642 air-shower events with reconstructed arrival direction agreeing with the coincident measurement of the SD-433 array.
This confirms the capability of ARISE to detect near-vertical air showers in the energy region around the second knee of the cosmic-ray spectrum.

As next steps, we plan to use simulated air showers to develop a dedicated energy reconstruction for ARISE and to reconstruct $X_\mathrm{max}$. In addition, we plan to study the detection efficiency of ARISE with respect to zenith angle and energy of the incoming primary particle. 

\bibliographystyle{ICRC}
\bibliography{bibliography}

\section*{Acknowledgments}
We thank Eloy de Lera Acedo and Quentin Gueuning for their support regarding the SKALA~v2 antennas. 
This project benefited from funding provided by the European Research Council (ERC) and the U.S.~National Science Foundation (NSF). 
Further acknowledgments are included with the full author list at: \url{https://www.auger.org/archive/authors_2026_07.html}

\end{document}